\documentclass[amsmath,amssymb,reprint,graphicx,aip]{revtex4-1}
\usepackage{graphicx}
\usepackage{dcolumn}
\usepackage{bm}

\usepackage[utf8]{inputenc}
\usepackage[T1]{fontenc}
\usepackage{mathptmx}
\usepackage{etoolbox}
\usepackage{soul}
\usepackage{color}

\begin{document}


\title{Simulations of ICRF fast-wave propagation in GTC using fully kinetic ion and reduced two-fluid models} 



\author{Beining Chen}
\affiliation{State Key Laboratory of Nuclear Physics and Technology, School of Physics, Fusion Simulation Center, Peking University, Beijing 100871, China}

\author{Ziyu Wang}
\email[Corresponding authors: ]{ziyuwangpku2002@gmail.com.}
\affiliation{State Key Laboratory of Nuclear Physics and Technology, School of Physics, Fusion Simulation Center, Peking University, Beijing 100871, China}
\affiliation{Institute of Plasma Physics, Hefei Institutes of Physical Science, Chinese Academy of Sciences, Hefei, China}

\author{Jian Bao}
\affiliation{Institute of Physics, Chinese Academy of Sciences, Beijing, China}

\author{Kseniia Kubareva}
\affiliation{Institute of Plasma Physics, Hefei Institutes of Physical Science, Chinese Academy of Sciences, Hefei, China}

\author{Yangyang Yu}
\affiliation{Honghu Future Energy (Shanghai) Ltd., Shanghai, China}

\author{Haotian Chen}
\affiliation{Honghu Future Energy (Shanghai) Ltd., Shanghai, China}
\affiliation{Shanghai Jiaotong University, Shanghai, 200240, China}

\author{Meng Chit Ho}
\affiliation{State Key Laboratory of Nuclear Physics and Technology, School of Physics, Fusion Simulation Center, Peking University, Beijing 100871, China}

\author{Junzhe Liu}
\affiliation{State Key Laboratory of Nuclear Physics and Technology, School of Physics, Fusion Simulation Center, Peking University, Beijing 100871, China}

\author{Luoxi Zeng}
\affiliation{State Key Laboratory of Nuclear Physics and Technology, School of Physics, Fusion Simulation Center, Peking University, Beijing 100871, China}

\author{Andong Xu}
\affiliation{State Key Laboratory of Nuclear Physics and Technology, School of Physics, Fusion Simulation Center, Peking University, Beijing 100871, China}

\author{Wei Zhang}
\affiliation{Institute of Plasma Physics, Hefei Institutes of Physical Science, Chinese Academy of Sciences, Hefei, China}

\author{Xinjun Zhang}
\affiliation{Institute of Plasma Physics, Hefei Institutes of Physical Science, Chinese Academy of Sciences, Hefei, China}

\author{Tieshuan Fan}
\affiliation{State Key Laboratory of Nuclear Physics and Technology, School of Physics, Fusion Simulation Center, Peking University, Beijing 100871, China}
\affiliation{Institute of Plasma Physics, Hefei Institutes of Physical Science, Chinese Academy of Sciences, Hefei, China}

\author{Baonian Wan}
\affiliation{Institute of Plasma Physics, Hefei Institutes of Physical Science, Chinese Academy of Sciences, Hefei, China}

\author{Zhihong Lin}
\affiliation{Honghu Future Energy (Shanghai) Ltd., Shanghai, China}

\author{Chang Liu}
\email[Corresponding authors: ]{changliu@pku.edu.cn.}
\affiliation{State Key Laboratory of Nuclear Physics and Technology, School of Physics, Fusion Simulation Center, Peking University, Beijing 100871, China}


\date{\today}

\begin{abstract}

Ion cyclotron resonance heating (ICRF) requires an accurate description of wave propagation, mode conversion, and resonant wave–particle interactions. Here, we develop an antenna-driven, time-domain module in the GTC, based on a reduced GeFi formulation with massless cold-fluid electrons and either fully kinetic ions (FKIs) or cold-fluid ions. The module is benchmarked against analytical fast-wave dispersion relations in a cylindrical configuration. The reported deviations are generally within 5\% for perpendicular propagation and within 10\% for the finite-parallel-wavenumber cases examined. The module also reproduces an inward-propagating wave pattern in an EAST equilibrium. A preliminary W7-X calculation reveals limitations associated with the available propagation domain and numerical boundary treatment. These results establish a basis for future investigations of ICRF mode conversion and nonlinear ion dynamics.

\end{abstract}


\maketitle 

\section{\label{introduction}INTRODUCTION}

Ion cyclotron resonance heating (ICRH) is an important auxiliary heating scheme in magnetically confined fusion devices, such as JET \cite{JET_Romanelli_2015}, ASDEX-Upgrade \cite{AUG_Staebler_2005}, JT-60U \cite{JT-60U_KIMURA199595}, W7-X \cite{W7-X_Slaby_2025} and EAST \cite{EAST_Zhang_2013,EAST_Zhang_2020,EAST_Zhang_2023}. Its efficiency depends on the coupling of radio-frequency power from the antenna to the plasma, wave accessibility, mode conversion, and resonant absorption \cite{Stix_1975,Stix1992,ITER_Physics_Expert_Group_1999}. In multispecies, finite-temperature plasmas with spatially varying magnetic fields, fast magnetosonic waves (FWs), ion cyclotron waves (ICWs), and ion Bernstein waves (IBWs) may coexist \cite{Bernstein_1958}. Resolving their propagation, cutoffs, resonances, and energy transfer is therefore important for understanding ICRH \cite{Perkins_1977}.

Previously, a research framework centered on the coupling of full wave codes in the frequency domain with transport or velocity distribution function evolution codes has now been established. Full wave codes such as TORIC \cite{TORIC_MBrambilla_1999}, AORSA \cite{AORSA_2000,AORSA_2001}, FEMIC \cite{FEMIC_Vallejos_2019,FEMIC_Zaar_2024}, and LEMan \cite{LEMan_MELLET2011570} are employed to solve wave field propagation and absorption in ICRH, while codes such as TRANSP \cite{TRANSP_PANKIN2025109611}, CQL3D \cite{CQL3D_Harvey_1992}, and ASCOT \cite{ASCOT_Sipilä_2021} are utilized to treat equilibrium transport and particle distribution evolution. This "full wave solver coupled with evolution code" paradigm has played a significant role in device design and experimental interpretation \cite{EAST_simu_Yin_2020,W7-X_simu_Machielsen_2021,ITER_simu_Bertrand_2000}. However, different components are typically not based on a single self-consistent model. Specifically, the wave field is most often treated within a linear or quasilinear framework at a prescribed frequency, while the particle response is commonly formulated in terms of quasilinear diffusion \cite{Kerbel_19853629}. As a result, several critical physical processes remain difficult to incorporate within a unified framework. These include the nonlinear feedback of fast particles on the wave field \cite{Kennel_1966}, nonlinear kinetic mode conversion \cite{Qin_1999,Chen_2016}, parametric decay instabilities (PDI) \cite{Chen_2025}, higher-order finite Larmor radius (FLR) effects \cite{Budé_2021,D_Van_Eester_1998}, and the self-consistent coevolution of the wave field with the background plasma. Such processes are very common and important in actual experimental devices \cite{EAST_Zhang_2023,Lu_2024,JIANG_2025}. Furthermore, in the vicinity of the resonance layer, or in the presence of a pronounced high energy ion tail, the applicability and computational efficiency of low-order FLR expansions are further compromised. Consequently, power deposition profiles as well as distribution evolution obtained from different coupling schemes generally exhibit considerable discrepancies \cite{Frank_2024}.

To address this limitation, a new ICRF module has been developed in this work, combining the GTC (Global Gyrokinetic Toroidal Code) framework \cite{GTC_Lin_1998} with the GeFi (Gyrokinetic electron and fully kinetic ion) model \cite{GeFi_Lin_2005}. This module differs from the conventional "full wave solver coupled with evolution code" paradigm in that it employs a time domain self-consistent simulation framework, in which the wave field and the background plasma evolve synchronously. This approach offers two principal advantages. First, the simulation is grounded in first principles with only minimal assumptions, such as the electron gyroaveraging approximation, thereby retaining the majority of ICRH physics, including nonlinear effects such as fast ion effects, wave–wave coupling, and higher order FLR effects. Second, the wave field evolution is computed in the time domain without invoking the single wave assumption, which eliminates the need for evaluating the Stix dielectric tensor and circumvents FLR expansions, thus facilitating the treatment of nonlinear effects.

The present GTC ICRF module provides two complementary ion descriptions: a reduced cold two-fluid model and a fully kinetic ion model coupled to massless cold-fluid electrons. Previous GTC studies verified high-frequency electromagnetic wave dispersion, including the IBW branch \cite{Yu_2022} and lower hybrid wave (LHW) propagation \cite{Bao_2016,Bao_2017}. Here, we extend the antenna-driven capability to fast-wave propagation and assess its applicability in representative tokamak and stellarator equilibria.

The remainder of this paper is organized as follows. Section~\ref{sec1:modles} describes the governing equations and analytical dispersion relations. Section~\ref{sec1:verification} benchmarks the numerical results against theory in a cylindrical configuration. Section~\ref{sec1:propagation_tests} presents propagation tests in EAST and W7-X equilibria. Section~\ref{sec1:conclusion} summarizes the results and outlines future developments.

\section{\label{sec1:modles}Simulation Model}

\subsection{\label{sec2:FKI}Fully kinetic ions with massless cold-fluid electrons}

The GeFi model employs a fully kinetic ion description together with a gyro-averaged electron model. For the FKIs, the dynamics are governed by the six-dimensional Vlasov equation in phase space:

\begin{equation}
    L f_i(\bm{r},\bm{v},t) = 0.
    \label{eq:Lf}
\end{equation}
where $\bm{r}$, $\bm{v}$, and $t$ denote the spatial position, velocity, and time of the ion, respectively; $f_i$ represents the ion distribution function; and $L$ is the nonlinear Vlasov operator, which can be decomposed into the equilibrium part $L_0$ and the perturbed part $\delta L, L=L_0+\delta L$:

\begin{equation}
    L_0 = \frac{\partial}{\partial t} + \bm{v}\cdot\nabla + \frac{q_i}{m_i c} \bm{v}\times\bm{B_0}\cdot\nabla_{\bm{v}}.
    \label{eq:L0}
\end{equation}
\begin{equation}
    \delta L = \frac{q_i}{m_i} \left( \delta \bm{E} + \frac{v}{c}\times\delta\bm{B} \right)\cdot\nabla_{\bm{v}}.
    \label{eq:dL}
\end{equation}
where $m_i$ and $q_i$ denote the ion mass and charge, respectively; $c$ is the speed of light; $\bm{B_0}$ is the background magnetic field while $\delta\bm{E}$ and $\delta\bm{B}$ are the perturbed electric and magnetic fields, respectively.
The ion distribution function $f_i$ can also be decomposed into an equilibrium part $f_{i0}$ and a perturbed part $\delta f_i$, where $f_{i0}$ satisfies the equation:

\begin{equation}
    L_0 f_{i0} = 0.
    \label{eq:L0f0}
\end{equation}
The uniform isotropic Maxwellian distribution $f_M \propto \exp\left( -\frac{m_i v^2}{2T_{i0}} \right)$ is one of the solutions to the equation, where $T_{i0}$ is the temperature of the ion. Define the weight function $w_i=\delta f_i/f_{i0}$, we can derive the weight evolution equation:

\begin{equation}
    \frac{dw_i}{dt} = -\frac{1-w_i}{f_{i0}} \delta L f_{i0}.
    \label{eq:dwdt}
\end{equation}
The equations of motion for the ions are given as follows:

\begin{equation}
    \frac{d\bm{v}}{dt} = \frac{q_i}{m_i} \left( \delta\bm{E} + \frac{\bm{v}}{c}\times \bm{B} \right),
    \label{eq:dvdt}
\end{equation}
\begin{equation}
    \frac{d\bm{r}}{dt} = v.
    \label{eq:drdt}
\end{equation}
where $\bm{B}=\bm{B_0}+\bm{\delta B}$. 
In GTC, the motion of FKI is advanced using the Boris method in magnetic coordinates \cite{Wei_2015}. The perturbed density $\delta n_i$ and perturbed current $\delta j_i$ contributed by the ions can be calculated from $\delta f_i$:

\begin{equation}
    \delta n_i = \int \delta f_i d\bm{v},
    \label{eq:dn}
\end{equation}
\begin{equation}
    \delta j_i = q_i \int \bm{v}\delta f_i d\bm{v},
    \label{eq:dj}
\end{equation}

Electrons in the original GeFi model are treated with a gyroaveraged approach \cite{Bao_2016}. However, in this work, for computational convenience and to reduce the computational cost, we adopt a massless cold-fluid electron model:

\begin{equation}
    \frac{\partial\delta n_e}{\partial t} + n_0 \hat{\bm{b_0}}\cdot\nabla \delta u_{e\parallel}=0,
    \label{eq:dnedt}
\end{equation}
\begin{equation}
    \frac{\partial \delta u_{e\parallel}}{\partial t} = \frac{q_e}{m_e} \left( \frac{\delta A_\parallel}{\partial t} + c\hat{\bm{b_0}}\cdot\nabla\delta\phi \right).
    \label{eq:duedt}
\end{equation}
As $m_e \to 0$, Eq.~(\ref{eq:duedt}) reduced to:

\begin{eqnarray}
    \frac{\delta A_\parallel}{\partial t} + c\hat{\bm{b_0}}\cdot\nabla\delta\phi =0.
    \label{eq:dadt}
\end{eqnarray}
Here, $\hat{\bm{b_0}}=\bm{B_0}/B_0$, $n_{e0}=n_{i0}=n_0$, $\delta\phi, \delta A_\parallel$ represent the perturbed electrostatic potential and parallel vector potential, respectively. Eq.~(\ref{eq:dadt}) indicates that the perturbed electric field in the parallel direction vanishes.

The field equations consist of two components. One of them is the gyroaveraged Poisson equation \cite{Bao_2016}:

\begin{eqnarray}
    & &\left( 1+\frac{\omega_{pe}^2}{\Omega_{ce}^2} \right)\nabla_\perp^2 \delta\phi - \frac{\omega_{pe}^2}{c^2} \frac{\omega_{pe}^2}{\Omega_{ce}^2} \frac{\delta\phi}{1+0.5\beta_e} \notag\\
    = &-&4\pi \left( q_i\delta n_i + q_e\delta n_e - q_e\frac{0.5\beta_e}{1+0.5\beta_e}\frac{\delta P_e}{T_e} \right) \notag\\
    &-& \frac{\omega_{pe}^2}{c^2} \frac{\omega_{pe}^2}{\Omega_{ce}^2} \frac{\chi}{1+0.5\beta_e}.
    \label{eq:poisson1}
\end{eqnarray}
where $\omega_{pe}^2=n_0 e^2/m_e \epsilon_0, |\Omega_{ce}|=eB_0/m_e$, and $\beta_e=8\pi n_0T_e/B_0^2, \delta P_e=\delta n_e T_{e0}+n_0\delta T_e$. Under the assumption of massless cold fluid electrons, we can neglect the electron temperature, so that $\beta_e \to 0, \delta P_e\to 0$, so Eq.~(\ref{eq:poisson1}) can be reduced to:

\begin{eqnarray}
    & &\left( 1+\frac{\omega_{pe}^2}{\Omega_{ce}^2} \right)\nabla_\perp^2 \delta\phi - \frac{\omega_{pe}^2}{c^2} \frac{\omega_{pe}^2}{\Omega_{ce}^2} \delta\phi \notag\\
    &=& -4\pi \left( q_i\delta n_i + q_e\delta n_e \right) - \frac{\omega_{pe}^2}{c^2} \frac{\omega_{pe}^2}{\Omega_{ce}^2} \chi.
    \label{eq:poisson2}
\end{eqnarray}
Here, the effective potential $\chi$ is derived from the perpendicular Ampère's law and the electron force balance equation, representing the potential field generated by the perturbed Lorentz force:

\begin{eqnarray}
    \nabla_\perp^2\chi = -\frac{1}{n_0 q_e c}\nabla_\perp\cdot \left(\bm{J_{i\perp}\times\bm{B_0}}\right).
    \label{eq:chi}
\end{eqnarray}

The other field equation is the parallel Ampère's law:

\begin{eqnarray}
    \nabla_\perp^2 \delta A_\parallel = -\frac{4\pi}{c} \left( \delta j_{\parallel i} + q_e n_0 \delta u_{\parallel e} \right).
    \label{eq:para_Ampere}
\end{eqnarray}
together with two potential definitions:

\begin{eqnarray}
    \delta \bm{E} = -\nabla \delta\phi - \frac{1}{c} \frac{\partial \bm{A}}{\partial t},
    \label{eq:def_E}
\end{eqnarray}
\begin{eqnarray}
    \delta \bm{B} = \nabla \times \bm{A}.
    \label{eq:def_B}
\end{eqnarray}
The FKI electromagnetic model then employs Eq.~(\ref{eq:dwdt})-(\ref{eq:dadt}) and Eq.~(\ref{eq:poisson2})-(\ref{eq:def_B}) as the governing equations, while simultaneously advancing the evolution of particles and fields in the time domain. Previous work has demonstrated that this model captures the dispersion relation of perpendicular kinetic IBW \cite{Yu_2022}, which reduces to FW as $T_{i0} \to 0$:

\begin{eqnarray}
    \frac{\omega^2}{k^2} = v_A^2 + \frac{\gamma T_{i0}}{m_i}.
    \label{eq:FKI_FW}
\end{eqnarray}
where $\omega=2\pi f$ and $k$ are the angular frequency and wavenumber of the wave, respectively, $v_A^2=B_0^2/4\pi n_0m_i$ is the Alfvén speed, and $\gamma=(f+2)/f$ depends on the degrees of freedom of the ions, with $\gamma=3$ adopted here due to the one dimensional propagation.

\subsection{\label{sec2:fluid}Reduced two-fluid model}

The computational efficiency of FKIs is relatively low, and numerical issues may arise during PIC deposition. Therefore, it is necessary to establish a reduced model to verify the standalone propagation module. In this work, a reduced two-fluid model is developed, in which the electron component continues to adopt the massless cold-fluid model, while the ion component is reduced to a cold-fluid model:

\begin{eqnarray}
    \frac{\partial \delta n_i}{\partial t} + n_{i0} \nabla_\perp\cdot \delta \bm{u_{i\perp}} = 0,
    \label{eq:dnidt}
\end{eqnarray}
\begin{eqnarray}
    \frac{\partial \delta \bm{u_{i\perp}}}{\partial t} = \frac{q_i}{m_i} \left( -\nabla_\perp \delta\phi + \delta \bm{u_{i\perp}} \times \bm{B} \right),
    \label{eq:duiperpdt}
\end{eqnarray}
\begin{eqnarray}
    \frac{\partial \delta u_{i\parallel}}{\partial t} = \frac{q_i}{m_i} \delta \bm{E_\parallel} =0.
    \label{eq:duparadt}
\end{eqnarray}
where $\delta \bm{u_{i\perp}}, \delta u_{i\parallel}$ represent the ion fluid velocities in the perpendicular and parallel directions, respectively. Thus, in this model, the ion current can be expressed as:

\begin{eqnarray}
    \delta \bm{j_i} = q_i n_0 \delta\bm{u_i} = q_i n_0 \left( \delta\bm{u_{i\perp}} + \delta u_{i\parallel} \hat{\bm{b_0}} \right).
    \label{fluidji}
\end{eqnarray}
In Eq.~(\ref{eq:duiperpdt}), we have assumed that $d\bm{A_\perp}/dt =0$.

In the frequency range of our interest, $k_\perp c \ll \omega_{pe}$, which implies $\nabla_\perp^2 \ll \omega_{pe}^2/c^2$. This allows the first term in Eq.~(\ref{eq:poisson2}) to be simplified to yield a reduced Poisson equation:

\begin{eqnarray}
    \delta\phi = \frac{B_0^2}{4\pi n_0^2 q_e^2} \left( q_i\delta n_i + q_e\delta n_e \right) + \chi.
    \label{eq:poisson3}
\end{eqnarray}

Eq.~(\ref{eq:dnedt})(\ref{eq:dadt})(\ref{eq:chi}-\ref{eq:def_B}) and (\ref{eq:dnidt}-\ref{eq:poisson3}) collectively constitute the governing equations of the reduced two-fluid model.
From these equations, we can derive the analytic dispersion relation satisfied by this model:

\begin{eqnarray}
    \left|
    \begin{matrix}
         S'-n_\parallel^2 & -iD & n_\parallel n_\perp \\
         iD & S'-n_\perp^2 & 0 \\
         n_\parallel n_\perp & 0 & P-1-n_\perp^2
    \end{matrix}
    \right| = 0.
    \label{eq:fluid_dispersion}
\end{eqnarray}
where

\begin{eqnarray}
    S' = S-1-\frac{\omega_{pe}^2}{\Omega_{ce}^2} = -\frac{\omega_{pi}^2}{\omega^2-\Omega_{ci}^2},
    \label{eq:S'}
\end{eqnarray}
Here, the $S, P, D$ are defined in the Stix's cold-fluid theory \cite{Stix1992}:

\begin{eqnarray}
    S = 1 - \sum_{s=i,e} \frac{\omega_{ps}^2}{\omega^2-\Omega_{cs}^2},
    \label{eq:def_S}
\end{eqnarray}
\begin{eqnarray}
    P = 1 - \sum_{s=i,e} \frac{\omega_{ps}^2}{\omega^2},
    \label{eq:def_P}
\end{eqnarray}
\begin{eqnarray}
    D = \sum_{s=i,e} \frac{\omega_{ps}^2}{\omega} \frac{\Omega_{cs}}{\omega^2-\Omega_{cs}^2}.
    \label{eq:def_D}
\end{eqnarray}
where $\omega_{ps}^2=n_0 q_s^2/m_s \epsilon_0, \Omega_{cs}=q_s B_0/m_s$. 

There are three major differences between this model and the Stix's cold-fluid model. First, $S$ is replaced by $S'$. When $\omega\approx\Omega_{ci}$, the difference between these two terms is a small quantity and can be neglected. Second, $P$ is replaced by $P - 1$, which eliminates the parallel electron Langmuir oscillations and thereby removes the corresponding restriction on the time step in simulations. Third, $S - n^2$ is replaced by $S' - n_\perp^2$; this is based on the assumption $\nabla^2 \approx \nabla_\perp^2$ in the GeFi model to facilitate calculations, so this approximation is strictly valid only for $k_\perp\gg k_\parallel$ \cite{GeFi_Lin_2005}. Simulations indicate that this approximation remains reasonably valid for $k_\parallel/k_\perp < 0.5$ when $\omega \approx \Omega_{ci}$ (See FIG.~\ref{fig:3_FWDR_kpara}). In typical experiments, $k_\parallel \approx 10 \ m^{-1}$ and $k_\perp \ge 30\ m^{-1}$, which justifies the validity of this approximation.

For massless cold-fluid electrons, $P \gg 1$. Therefore, Eq.~(\ref{eq:fluid_dispersion}) can be simplified to:

\begin{eqnarray}
    \left( n_\parallel^2 - S' \right) \left( n_\perp^2 - S' \right) = D^2.
    \label{eq:reduced_fluid_dispersion}
\end{eqnarray}

In the perpendicular direction, $n_\parallel=0$, it becomes:

\begin{eqnarray}
    \omega^2 = k_\perp^2 v_A^2.
    \label{eq:CAW}
\end{eqnarray}
which corresponds to the compressional Alfvén wave (CAW).

In the parallel direction, we assume $n_\perp \gg n_\parallel$ instead of setting $n_\perp =0$, yielding that:

\begin{eqnarray}
    k_\parallel^2 v_A^2 = \frac{\omega^2}{1 - \frac{\omega^2}{\Omega_{ci}^2}}.
    \label{eq:SAW}
\end{eqnarray}
which corresponds to the shear Alfvén wave modified by the ion cyclotron frequency.
Of course, for the GeFi model, due to the assumption regarding $k_\parallel$, we are currently unable to achieve this; however, simulations can be performed for smaller $k_\parallel$ values as described previously.

\section{\label{sec1:verification} Numerical verification against analytical dispersion relations}

\subsection{\label{ss1:FW_DR_k0} Perpendicular FW dispersion relation}

An external antenna potential is prescribed as in Eq.~(\ref{eq:antenna_set}) to excite waves at a specified frequency and toroidal mode number. The resulting self-consistent plasma response is analyzed to extract the perpendicular wavenumber.

\begin{eqnarray}
    \delta \phi_{ant} (\bm{r},t) = \delta \phi_0(r,\theta) \cos(n\zeta) \cos(\omega t).
    \label{eq:antenna_set}
\end{eqnarray}
where $n$ is the toroidal mode number, $\zeta$ is the toroidal angle, and $\omega$ is the angular frequency.
Therefore, by adjusting $n$ and $\omega$, and combining them with the $k_\perp$ obtained from simulations, we can obtain a comparison of the dispersion relations.
The amplitude of the antenna is artificially chosen to ensure that it does not perturb the original equilibrium. Once $\delta \phi$ is obtained by solving the Poisson equation in GTC, this external antenna potential is added to it.

The benchmark uses an annular cylindrical domain with major-radius parameter $R = 10 m$, radial coordinate $r \in [6, 7] m$, $B_0 = 3.5 T$, deuterium density $n_0 = 5 \times 10^{19} m^{-3}$, and reference ion temperature $T_{i0} = 10 eV$. The ion cyclotron frequency is 26.7 MHz. Additionally, we assume a large, spatially uniform safety factor $q=10$ to ensure $B_\theta \ll B_\zeta$ .

For the FKI model, we employ a total of $N_\psi \times N_\theta \times N_\zeta \times N_{cell} = 600 \times 360 \times 32 \times 200 \approx 10^9$ macro-particles to ensure stability during long-term evolution. The cold-fluid calculation uses the same field grid without particle markers. Damping layers of 50 radial grid points are applied at both boundaries to reduce reflections. A Gaussian-shaped antenna is positioned 100 grid points away from the outer boundary, with a poloidal full width at half maximum (FWHM) of $25^\circ$ and a radial FWHM of 10 grid points.

\begin{figure}[!hbt]
\includegraphics[width=0.5\textwidth]{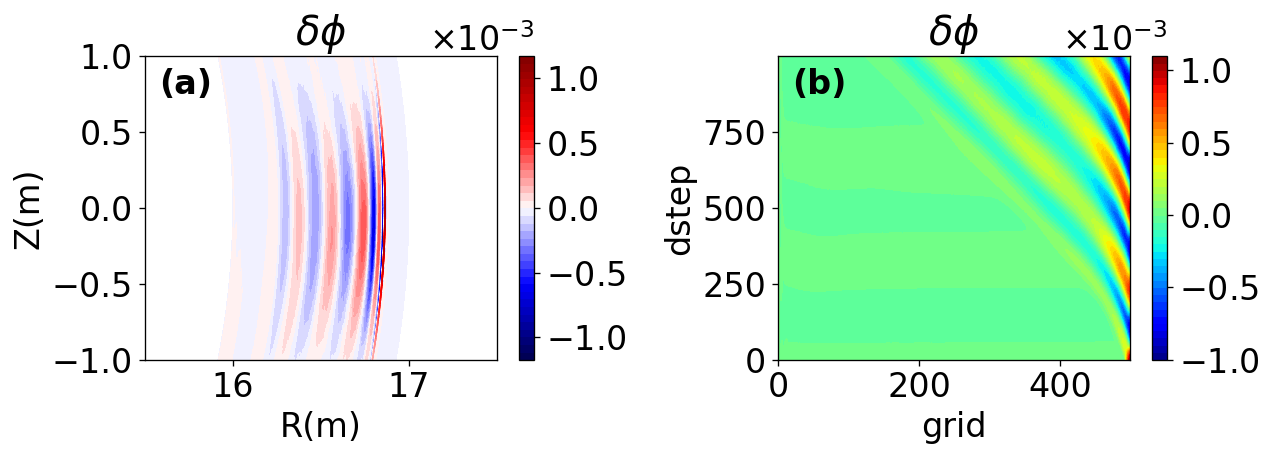}
\caption{\label{fig:1_FKI_FW_profile}
Antenna-driven perpendicular fast-wave propagation in the cylindrical benchmark: (a) instantaneous poloidal distribution of $\delta \phi$ near the antenna and (b) radial evolution of $\delta \phi$ along $\theta = 0$. The inward-propagating wave is resolved, while the outward-propagating component is attenuated by the boundary damping layer.
}
\end{figure}

A typical propagation case is shown in FIG.~\ref{fig:1_FKI_FW_profile}. FIG.~\ref{fig:1_FKI_FW_profile}(a) displays the poloidal distribution of the electric potential $\delta \phi$ at a specific time slice, while FIG.~\ref{fig:1_FKI_FW_profile}(b) illustrates the temporal evolution of the $\delta\phi$ distribution along the line $\theta=0$.

\begin{figure}[!hbt]
\includegraphics[width=0.5\textwidth]{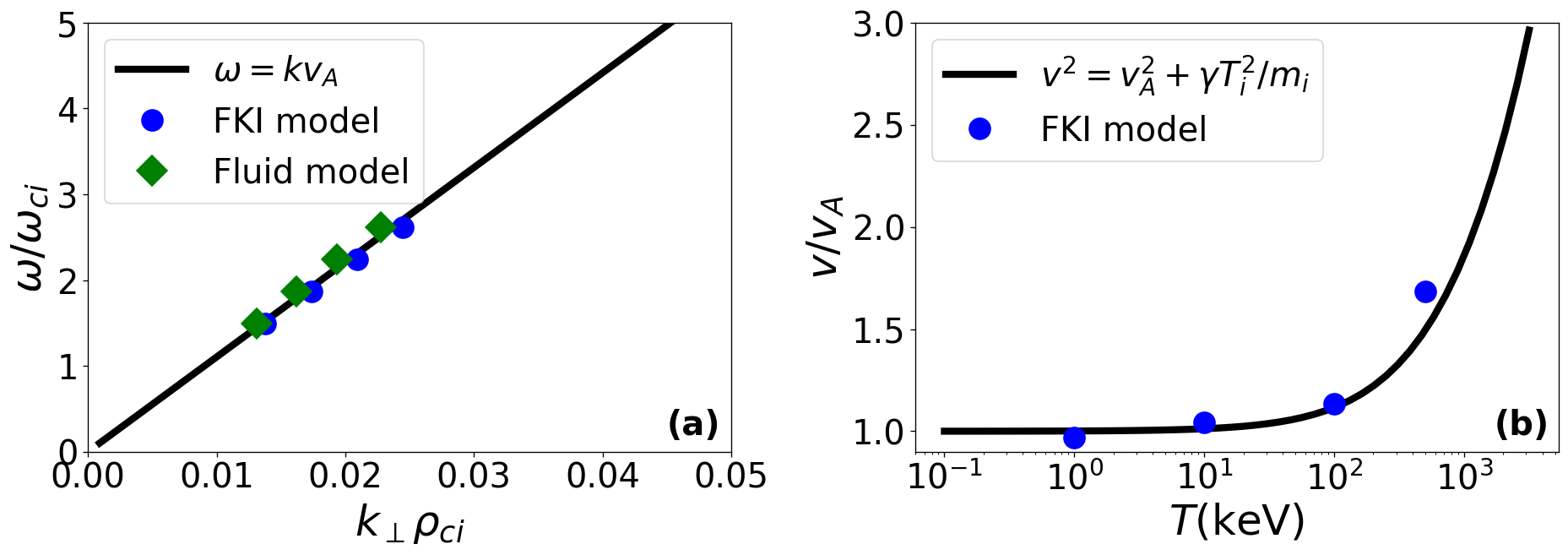}
\caption{\label{fig:2_FWDR_k0_T0}
Numerical fast-wave dispersion benchmarks for perpendicular propagation: (a) frequency scan for the FKI and cold-fluid models and (b) ion-temperature scan for the FKI model. The analytical curves correspond to Eqs.~(\ref{eq:CAW}) and (\ref{eq:FKI_FW}), respectively. The reported deviations are generally within 5\%, increasing to approximately 10\% at $T_{i0} = 500 keV$.
}
\end{figure}

It is evident that the FW is excited by the antenna located at grid 500 and propagates inward over time. The outward-propagating component is reduced by the boundary decay region at the outer boundary. Due to the dispersion characteristics of the FW, where the phase velocity equals the group velocity ($v_p = v_g = v_A$), the wavefront propagates forward at the same speed as the first wave peak. The perpendicular wavenumber $k_\perp$ can be obtained via Fourier transform, and a frequency scan yields the dispersion relation comparison shown in FIG.~\ref{fig:2_FWDR_k0_T0}(a).

Additionally, To examine finite-ion-temperature effects, we perform a temperature scan using the FKI model and compare the results with the warm fast-wave approximation in Eq.~(\ref{eq:FKI_FW}). The cold-fluid model has no ion-temperature dependence and is therefore omitted from FIG.~\ref{fig:2_FWDR_k0_T0}(b). At the highest temperature, the observed departure may reflect the limited validity of the warm-fluid approximation, numerical resolution, or both. A comparison with the fully kinetic dispersion and convergence tests is needed to distinguish these effects.

\subsection{\label{ss2:FW_DR_kpara}$k_\parallel \neq 0$ FW dispersion relation}

\begin{figure}[!hbt]
\includegraphics[width=0.4\textwidth]{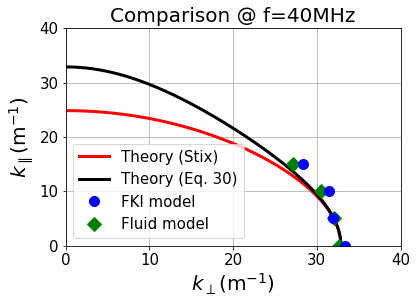}
\caption{\label{fig:3_FWDR_kpara}
Comparison of the FKI and reduced cold-fluid simulations with the reduced-model and full Stix fast-wave dispersion relations at $f = 40 MHz$. Excessively high $k_\parallel$ induces numerical instability, while the overall deviation remains within 10\%.
}
\end{figure}

For simulations with $k_\parallel \neq 0$, the toroidal mode number $n$ of the antenna must be specified. In the cylindrical configuration, the axial length is set to $2\pi R$ by default. Also, GTC supports toroidal periodicity: the full torus (or cylinder) can be divided into $m_t$ identical sectors, and periodic boundary conditions are applied to reduce the simulation domain and accelerate the computation. Therefore, the parallel wave number becomes

\begin{eqnarray}
    k_\parallel = \frac{2\pi}{\lambda_\parallel} = \frac{2\pi}{\frac{2\pi R}{n m_t}} = \frac{n m_t}{R}.
    \label{eq:kpara_n}
\end{eqnarray}
for a fixed $n$ and $m_t$. The comparison is shown in FIG.~\ref{fig:3_FWDR_kpara}. Note that the theoretical values are derived from Eq.~(\ref{eq:reduced_fluid_dispersion}), which deviates from those obtained via the Stix dispersion relation at larger $k_\parallel$, as previously discussed. Only data points with $k_\parallel \leq 15 m^{-1}$ are presented, as excessively high $k_\parallel$ induces numerical instability. The overall deviation between simulations and theory remains within 10\%.

\section{\label{sec1:propagation_tests} Propagation tests in typical configurations}

The following tests assess fast-wave propagation in representative toroidal equilibria. Mode conversion to ICWs or IBWs, resonant absorption, and heating efficiency are outside the scope of the present verification.

\subsection{\label{ss3:EAST} EAST}

\begin{figure}[!hbt]
\includegraphics[width=0.5\textwidth]{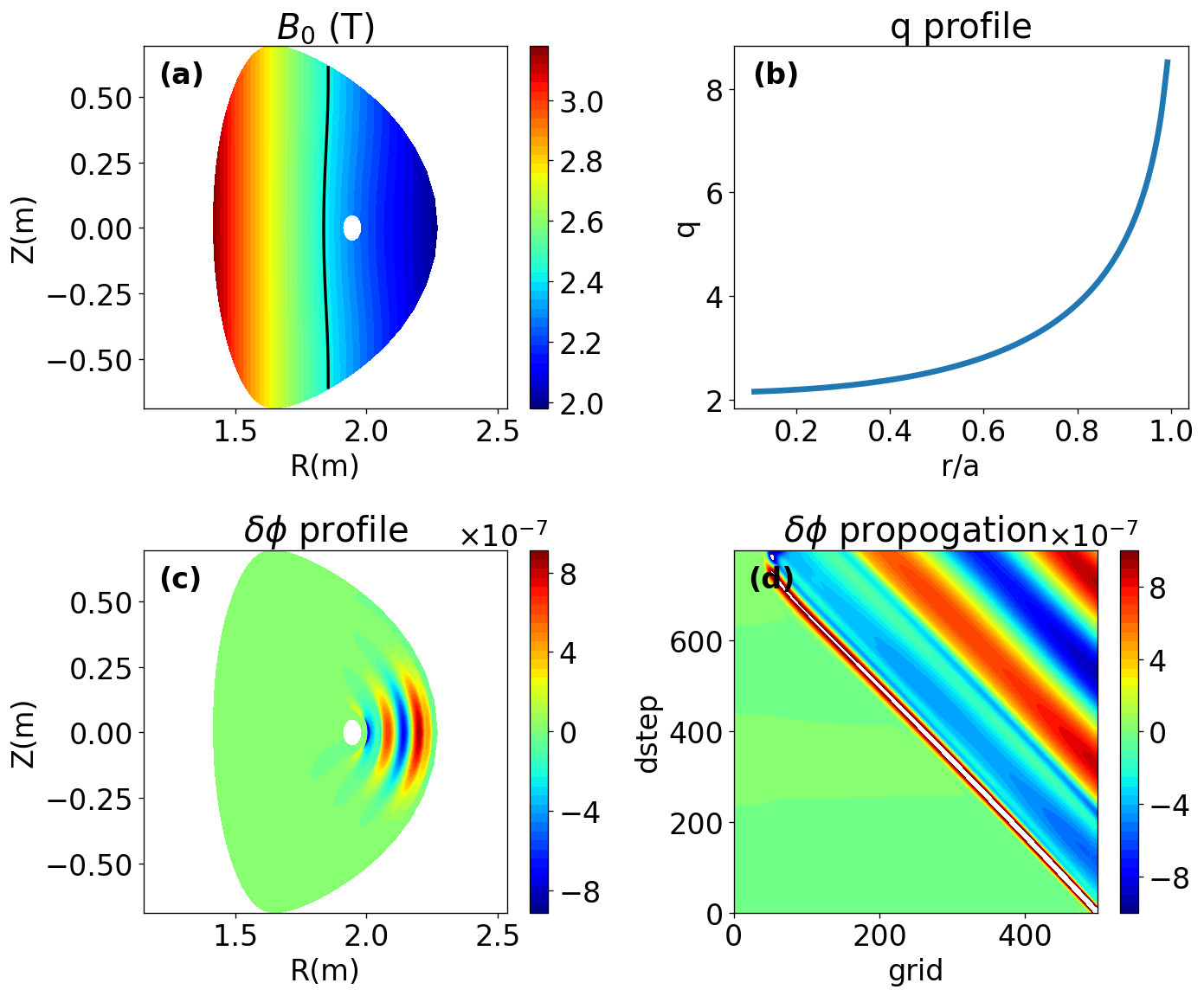}
\caption{\label{fig:4_EAST}
Fast-wave propagation in an EAST equilibrium. (a) Equilibrium magnetic field distribution, with the black lines indicating the resonance layers. (b) Equilibrium $q$ profile. (c) Poloidal cross-section of the $\delta \phi$, showing cutoff before reaching the magnetic axis. (d) Radial propagation of the $\delta \phi$ as a function of time. A clear FW waveforms can be observed in (c)(d).
}
\end{figure}

For the EAST configuration [FIG.~\ref{fig:4_EAST}(a)(b)], we adopt a commonly used antenna frequency of $f=37 MHz$. At this frequency, the resonance layer corresponds to an approximately vertical line on the high-field side of the magnetic axis, as indicated by the black lines in FIG.~\ref{fig:4_EAST}(a). Since GTC cannot yet properly handle the magnetic axis boundary condition for high-m modes, which means that the FW cannot pass through the magnetic axis without disturbance, we exclude a small region around the magnetic axis and terminate the simulation before the FW wavefront reaches it. The poloidal FWHM of the antenna is set to $25^\circ$, which closely matches the actual antenna width. At the antenna location, $k_\parallel = 7.5 m^{-1}$ , which corresponds to $n=1$ and $m_t=18$ after conversion. 

FIG.\ref{fig:4_EAST}(c) and \ref{fig:4_EAST}(d) show an inward-propagating potential perturbation from the antenna region toward the inner simulation boundary. The observed pattern is consistent with fast-wave propagation. We plot $\delta \phi$ to visualize the spatial and temporal evolution of the driven wave. This diagnostic is sufficient for a qualitative comparison of wavefronts but does not determine the electromagnetic polarization or power deposition. The full electric field can be reconstructed from the potentials, and its complex amplitude at the antenna frequency can be extracted by Fourier analysis to obtain the left- and right-hand polarized components in a local field-aligned basis.

\subsection{\label{ss3:W7X} W7-X}

\begin{figure}[!hbt]
\includegraphics[width=0.5\textwidth]{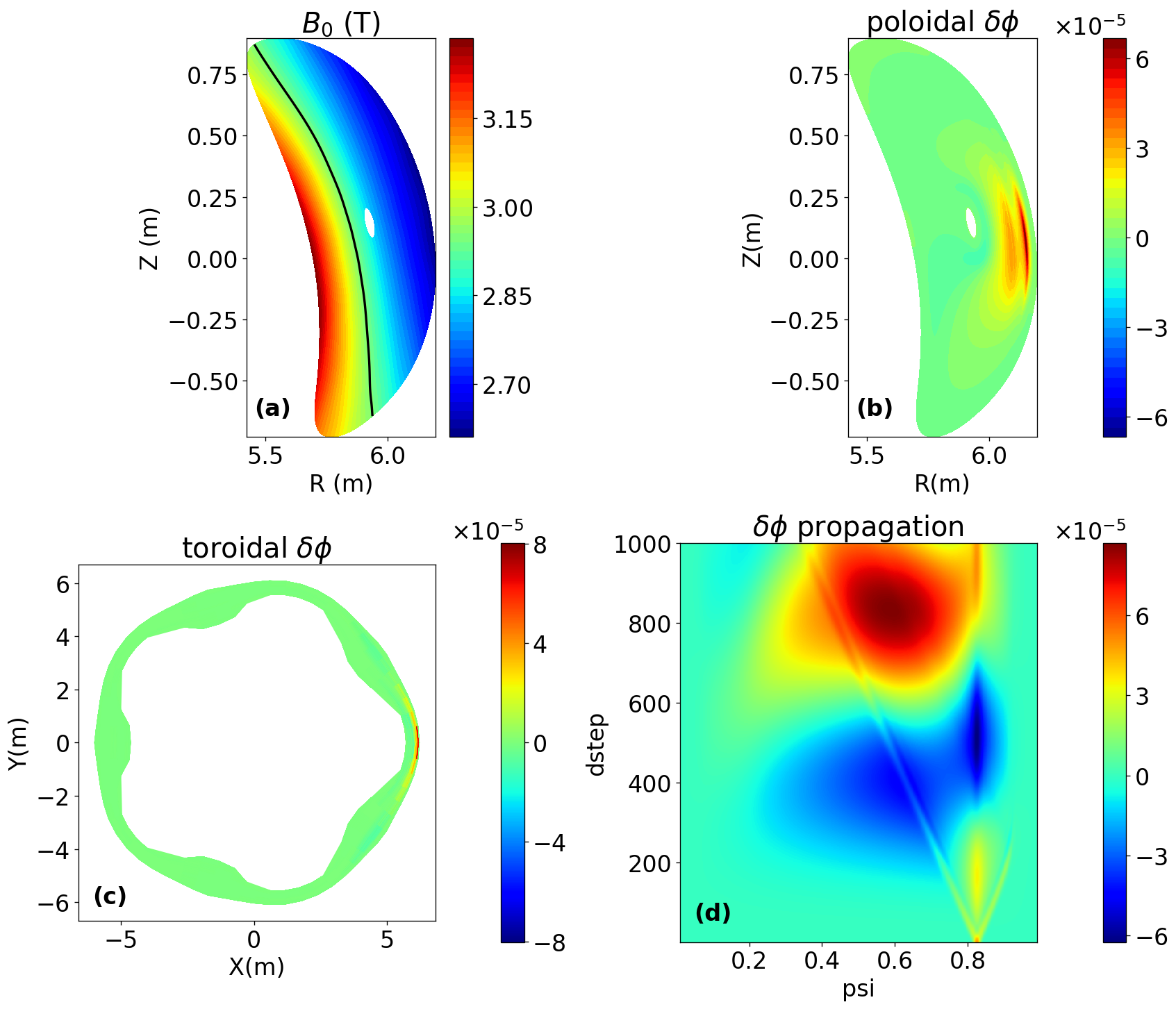}
\caption{\label{fig:5_W7X}
Fast-wave propagation in a W7-X configuration. (a) Equilibrium magnetic field distribution, with the black lines indicating the resonance layers. (b) Poloidal and (c) toroidal cross-section of the $\delta \phi$, showing cutoff before reaching the magnetic axis. (d) Radial propagation of the $\delta \phi$ as a function of time. Here, no clear waveform is observed, likely because the propagation distance is too short compared to the wavelength.
}
\end{figure}

For the W7-X configuration, we adopt an antenna frequency of $f=45 MHz$, so that the resonance layer lies on the high-field side of the magnetic axis, as indicated by the black line in FIG.~\ref{fig:5_W7X}(a). Unlike the EAST case, W7-X has a fully three-dimensional magnetic field, so a simple wedge-like simulation with a single prescribed $m_t$ is not applicable, and $k_\parallel$ cannot be made arbitrarily large. Instead, we model the antenna using a toroidal Gaussian distribution. The simulation employs 64 toroidal planes, and the toroidal FWHM of the antenna is set to $20^\circ$, which is larger than that of the actual antenna.

The simulation results for the W7-X case are shown in FIG.~\ref{fig:5_W7X}(b)-(d), which display the poloidal profile, toroidal profile, and temporal evolution of $\delta \phi$, respectively. A distinct fast-wave train is not resolved in FIG.~\ref{fig:5_W7X}(b)–(d). One possible explanation is that the usable propagation region between the outer damping layer and the artificial inner boundary is too short relative to the estimated local wavelength (approximately 0.1 m). Other possible contributors include toroidal resolution, the antenna spectrum, and the field-solver approximations in a three-dimensional equilibrium. Further tests varying the inner boundary, damping width, and grid resolution are required before the dominant cause can be identified.

\section{\label{sec1:conclusion} Conclusion}

We have developed an antenna-driven, time-domain ICRF module in GTC using either fully kinetic ions or a reduced cold-fluid ion response, with massless cold-fluid electrons in both cases. Cylindrical benchmarks show agreement with analytical fast-wave dispersion, with reported deviations generally within 5\% for perpendicular propagation and within 10\% for the finite-parallel-wavenumber cases investigated. The EAST test resolves an inward-propagating wave pattern. In contrast, a clear wave train is not resolved in the preliminary W7-X calculation. The present results verify the module within the tested parameter range and identify numerical limitations that must be addressed before quantitative stellarator applications.

Future work will first address the regularity conditions at the magnetic axis for high-poloidal-mode-number perturbations, and the treatment of damping boundaries. Quantitative benchmarking against independent wave solvers in nonuniform toroidal equilibria will then be pursued. Subsequent developments will include ICW/IBW mode conversion, resonant particle interactions, additional electron physics where required, and a more realistic antenna model that incorporates vacuum coupling and antenna geometry.

\begin{acknowledgments}
The authors would like to thank Hua Zhou, Lan Yin, Yihai Liao, Tao Jin, Hua Yang, Lihua Zheng, Liuheng Wu, Xiaogang Wang, Yangbo Lou, Zhibin Guo, Julien Hillairet, Hiro Bhattarai, Jiafeng Chang, Juan Huang, Ming Xu, Xishuo Wei, Yifeng Feng, Felix Dingwell, Zijian Bian, Yuahao Ma, Tiannan Wu, Jinhang Li, Haixin Wu, Zhemin Shen, and other colleagues for their valuable discussions and suggestions.
\end{acknowledgments}

\section*{Funding}
This work was supported by the National MCF Energy R\&D Program of China (Grant No. 2025YFE03000100).

\section*{Data Availability Statement}
The data that support the findings of this study are available from the corresponding author upon reasonable request.

\nocite{*}
\section*{References}
\bibliography{Article}

\end{document}